\documentclass[journal=mamobx,manuscript=article,email=false]{achemso}
\SectionNumbersOn
\usepackage[T1]{fontenc}
\usepackage{amsmath,amssymb,bm}
\usepackage{graphicx,booktabs,siunitx}
\usepackage{xcolor,placeins,xurl,float}
\usepackage[hidelinks]{hyperref}
\hypersetup{pdfauthor={Jun-Yang Liu, Wei-Ling Huang, Xu-Chen Gan, and Yi-Xin Liu},
  pdftitle={Accelerating Phase Equilibrium Calculations for Multi-Component Polymer Systems with Gradient-Enhanced Active Learning}}

\newcommand{\fref}[1]{Figure~\ref{fig:#1}}
\newcommand{\sref}[1]{Section~\ref{sec:#1}}
\title{Accelerating Phase Equilibrium Calculations for Multi-Component Polymer Systems with Gradient-Enhanced Active Learning}
\author{Jun-Yang Liu}
\author{Wei-Ling Huang}
\author{Xu-Chen Gan}
\author{Yi-Xin Liu}
\affiliation[Fudan University]{State Key Laboratory of Molecular Engineering of Polymers, Department of Macromolecular Science, Fudan University, Shanghai 200433, China}

\AtBeginDocument{\singlespacing}
\begin{document}

\begin{tocentry}
\centering
\noindent\includegraphics[width=\linewidth,height=1.71in,keepaspectratio]{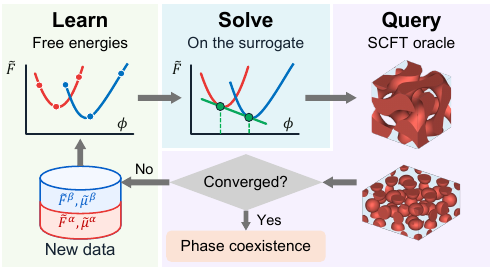}\par\vfil
\end{tocentry}

\begin{abstract}
Accurately constructing phase diagrams for multi-component polymer systems is a critical yet computationally challenging task. The primary bottleneck arises from repeated, expensive evaluations of free energies through self-consistent field theory (SCFT), especially when complex ordered phases and multi-phase coexistence are involved. Herein, we present an active learning framework that accelerates phase equilibrium calculations by reducing the number of expensive SCFT evaluations required to locate coexistence compositions. The framework treats a canonical-ensemble SCFT calculation as a black-box thermodynamic oracle that returns both the free energy and effective chemical potentials. These labels are used to construct gradient-enhanced surrogate free-energy surfaces, on which phase-equilibrium solvers predict coexistence points and acquisition strategies select the next compositions to evaluate. This closed-loop learn--solve--query strategy provides a practical route for resolving complex polymer phase diagrams with substantially fewer oracle calls.
\end{abstract}

\section{Introduction}\label{sec:intro}

A quantitative phase diagram for a polymer blend must resolve the compositions of coexisting phases and the extent of the coexistence regions. This information is essential for exploiting blending as a means of controlling polymer self-assembly\cite{matsen1995phase,matsen2003new,liu2017field,yadav2019effects,xie2023progress,wang2025scft,xie2025process}. Self-consistent field theory (SCFT) provides a well-established basis for these calculations\cite{matsen2002standard}, but determining coexistence between ordered phases remains computationally demanding. Each trial composition requires a self-consistent solution for the specified structure, while the equilibrium compositions are themselves unknown. Reducing the number of SCFT evaluations required to determine these compositions is therefore central to efficient phase-diagram construction.

Existing approaches formulate this search in different ensembles. In the canonical ensemble (CE), coexistence requires a common tangent to the phase free-energy curves\cite{whitmore1985theory}, or a common tangent plane for ternary mixtures. Grand canonical ensemble (GCE) SCFT instead uses chemical potentials as inputs and determines coexistence from equal grand potentials\cite{matsen1995phase}. A representative CE--GCE workflow first uses CE calculations to identify candidate phases and obtain initial chemical-potential estimates, then performs GCE calculations to locate coexistence\cite{matsen2003new}. Additional routes include Gibbs-ensemble (GE) minimization at a prescribed overall composition\cite{mester2013numerical} and semi-grand-canonical-ensemble (semi-GCE) calculations with mixed composition and chemical-potential controls for ternary blends\cite{xie2023theory}. These developments make coexistence calculations more accessible, but their implementations use different thermodynamic variables and ensemble-specific SCFT formulations.

To enable coexistence methods formulated in different ensembles to be used exclusively through CE calculations, we previously developed a unified CE framework\cite{huang2025unified}. It provides a consistent way to map CE free energies and effective chemical potentials to GCE grand potentials and GE free-energy objectives. Each sampled phase state therefore needs only one CE-SCFT calculation, whose outputs can be used in different ensemble representations without further SCFT evaluations. This capability provides a common basis for developing advanced phase diagram algorithms without embedding each solver in a different SCFT formulation.

Efficient phase-diagram construction, however, also requires reducing the number of expensive SCFT evaluations. In the widely used CE--GCE workflow, sparse CE-SCFT calculations estimate the chemical-potential search interval for binary coexistence\cite{matsen2003new,park2022alternating}. Locating the grand-potential intersection then requires GCE-SCFT evaluations of both phases at each trial chemical potential. Dense scanning is costly, while $n$-section refinement reduces the number of trials but still requires new evaluations at each stage. Selecting and refining the interval can also require prior knowledge and repeated human decisions. These costs become more substantial for ternary blends, where tracing a pair of coexistence curves requires continuation in an additional thermodynamic variable.

Active learning offers a more efficient way to address this sampling problem by using accumulated information to select subsequent calculations\cite{mackay1992information,cohn1994improving,cohn1996statistical}. It has been applied to materials phase-diagram construction\cite{lookman2019active,kusne2020closed,tian2021determining} through uncertainty sampling\cite{terayama2019efficient,dai2020efficient} and combined with SCFT for autonomous block copolymer phase identification and boundary refinement\cite{zhao2021autonomous}. For polymer-blend coexistence, our previously proposed unified CE framework provides a direct thermodynamic basis for such learning. The learning objective is then to predict coexisting compositions that satisfy the thermodynamic equilibrium conditions.

Here, we develop a gradient-enhanced active learning algorithm based on the unified CE framework to automate and accelerate two-phase coexistence calculations. Surrogates are constructed from free energies and effective chemical potentials obtained by CE-SCFT. Coexistence predictions on these surrogates guide new evaluations in a learn--solve--query loop. The method offers two main advantages. First, starting from sparse data over a broad composition range, the loop rapidly localizes the coexistence endpoints and refines their positions through targeted sampling. This efficient, localized sampling avoids extensive evaluations away from the coexistence region, thereby enabling substantial acceleration of coexistence calculations. Second, both localization and refinement proceed without human decision or intervention.

Ordered-phase SCFT benchmarks on a binary polymer blend demonstrate that active learning reduces the number of SCFT evaluations by two to four orders of magnitude compared with conventional uniform CE-GCE scanning. Even relative to direct root-finding and optimization algorithms coupled to the same SCFT oracle, it cuts the required evaluations by roughly half. The algorithm further extends to computationally more demanding ternary blends, quantitatively resolving both two-phase coexistence regions and adjoining three-phase equilibria.

\section{Methods}\label{sec:methods}

\subsection{Two-Phase Equilibria}\label{sec:equilibrium}

\begingroup
\setlength{\abovedisplayskip}{9pt plus 2pt minus 1pt}
\setlength{\belowdisplayskip}{9pt plus 2pt minus 1pt}
\setlength{\abovedisplayshortskip}{2pt plus 1pt}
\setlength{\belowdisplayshortskip}{5pt plus 1pt}
The thermodynamic formulation follows our previously proposed unified CE framework for multicomponent polymer phase equilibria\cite{huang2025unified}. This framework expresses coexistence using CE free energies and effective chemical potentials, allowing the corresponding GCE and GE conditions to be computed without changing the underlying SCFT formulation in different ensembles.
For an incompressible mixture containing $n_c$ components, the volume fractions satisfy
\begin{equation}
\sum_{p=1}^{n_c}\phi_p=1.
\label{eq:w1}
\end{equation}
For each phase, we express the CE free energy as $\widetilde F=Nv_0F/(Vk_{\mathrm B}T)$, where $F$ is the total free energy, $V$ is the system volume, $N$ is a fixed chain-length scale used for normalization, and $v_0$ is the segment volume.
Choosing component $n_c$ as the chemical-potential reference leaves $n_c-1$ independent composition variables, collected in $\boldsymbol{\phi}=(\phi_1,\ldots,\phi_{n_c-1})$. With $\phi_{n_c}=1-\sum_{p=1}^{n_c-1}\phi_p$, the free energy is written as $\widetilde F(\boldsymbol{\phi})$. The effective chemical potentials, normalized consistently with $\widetilde F$, are
\begin{equation}
\widetilde\mu_p \equiv\mu_p-\mu_{n_c} =\frac{\partial\widetilde F}{\partial\phi_p}, \qquad p=1,\ldots,n_c-1.
\label{eq:w2}
\end{equation}
The derivative is taken with respect to an independent composition variable, with the reference-component fraction determined by incompressibility. The effective chemical potential of the reference component is zero.

Equilibrium between phases $\alpha$ and $\beta$ requires equality of the effective chemical potentials,
\begin{equation}
\widetilde\mu_p^{\alpha} =\widetilde\mu_p^{\beta} =\widetilde\mu_p, \qquad p=1,\ldots,n_c-1,
\label{eq:w3}
\end{equation}
and equality of the tangent-plane intercepts,
\begin{equation}
\widetilde F^{\alpha}-\widetilde F^{\beta} =\sum_{p=1}^{n_c-1} \left(\phi_p^{\alpha}-\phi_p^{\beta}\right)\widetilde\mu_p.
\label{eq:w4}
\end{equation}
Here, $\widetilde F^{\alpha}$ and $\widetilde F^{\beta}$ are evaluated at the respective phase compositions. Geometrically, the two phases share a common tangent hyperplane to their CE free-energy surfaces. This reduces to a common tangent line for binary mixtures and a common tangent plane for ternary mixtures.

A Legendre transform defines the GCE-equivalent free energy,
\begin{equation}
\widetilde F_g =\widetilde F-\sum_{p=1}^{n_c-1}\phi_p\widetilde\mu_p.
\label{eq:w5}
\end{equation}
For each phase branch, the composition corresponding to a specified effective chemical potential satisfies $\nabla_{\boldsymbol{\phi}}\widetilde F=\boldsymbol{\widetilde\mu}$. At common effective chemical potentials, the coexistence condition becomes
\begin{equation}
\widetilde F_g^{\alpha}(\boldsymbol{\widetilde\mu}) =\widetilde F_g^{\beta}(\boldsymbol{\widetilde\mu}).
\label{eq:w6}
\end{equation}
For a binary mixture, this equality is a one-dimensional root-finding problem in the single independent effective chemical potential. The compositions of the two phases are recovered from their respective branches at the intersection. Both the transformed potentials and the composition mapping can be constructed from CE free energies and their derivatives (i.e., effective chemical potentials).

The same equilibrium can also be obtained by minimizing the total free energy in a GE representation at a prescribed overall composition $\boldsymbol{\phi}^{0}$\cite{mester2013numerical}. Writing $v^{\alpha}$ and $v^{\beta}$ for the phase volume fractions gives
\begin{equation}
G =v^{\alpha}\widetilde F^{\alpha}(\boldsymbol{\phi}^{\alpha}) +v^{\beta}\widetilde F^{\beta}(\boldsymbol{\phi}^{\beta}),
\label{eq:w7}
\end{equation}
subject to
\begin{equation}
v^{\alpha}+v^{\beta}=1, \qquad v^{\alpha}\boldsymbol{\phi}^{\alpha} +v^{\beta}\boldsymbol{\phi}^{\beta} =\boldsymbol{\phi}^{0},
\label{eq:w8}
\end{equation}
with nonnegative phase fractions and compositions within the physical composition domain. Introducing Lagrange multipliers $\boldsymbol{\lambda}$ for the mass-conservation constraint\cite{emelianenko2006new}, stationarity of the Lagrangian $\mathcal{L}=v^{\alpha}\widetilde F^{\alpha}+(1-v^{\alpha})\widetilde F^{\beta}-\boldsymbol{\lambda}\cdot[v^{\alpha}\boldsymbol{\phi}^{\alpha}+(1-v^{\alpha})\boldsymbol{\phi}^{\beta}-\boldsymbol{\phi}^{0}]$ with respect to $\boldsymbol{\phi}^{\alpha}$, $\boldsymbol{\phi}^{\beta}$, and $v^{\alpha}$ for an interior solution with both phases present yields $\widetilde\mu_p^{\alpha}=\widetilde\mu_p^{\beta}=\lambda_p$ and $\widetilde F_g^{\alpha}=\widetilde F_g^{\beta}$. These first-order stationarity conditions are identical to the CE common-tangent and GCE equal-grand-potential conditions above. For a binary mixture with $\phi^{\alpha}<\phi^{0}<\phi^{\beta}$, the phase fractions follow the lever rule,
\begin{equation}
v^{\alpha} =\frac{\phi^{\beta}-\phi^{0}}{\phi^{\beta}-\phi^{\alpha}}, \qquad v^{\beta} =\frac{\phi^{0}-\phi^{\alpha}}{\phi^{\beta}-\phi^{\alpha}}.
\label{eq:w9}
\end{equation}
Substituting these expressions into $G$ yields an objective depending only on the two phase compositions, while the overall composition remains fixed. Thus, the CE common-tangent construction, GCE potential intersection, and GE minimization can all be evaluated using the same CE thermodynamic data.
\par\endgroup

\subsection{Black-Box Oracle}\label{sec:oracle}

To separate phase-equilibrium determination from expensive thermodynamic evaluations, we abstract the free-energy calculation as a black-box oracle. For a candidate phase $\varphi$, the oracle is defined by the input--output mapping
\begin{equation}
\mathcal B^{\varphi}:\boldsymbol{\phi} \longmapsto \left\{ \widetilde F^{\varphi}(\boldsymbol{\phi}), \boldsymbol{\widetilde\mu}^{\varphi}(\boldsymbol{\phi}) \right\}.
\label{eq:w10}
\end{equation}
Here, $\boldsymbol{\phi}=(\phi_1,\ldots,\phi_{n_c-1})$ contains the independent volume fractions. For each queried composition, the oracle returns the scalar CE free energy and the vector of effective chemical potentials, whose components satisfy
\begin{equation}
\widetilde\mu_p^{\varphi} =\frac{\partial\widetilde F^{\varphi}}{\partial\phi_p}, \qquad p=1,\ldots,n_c-1.
\label{eq:w11}
\end{equation}
In the SCFT applications, these quantities are obtained from the converged state of the specified phase. This abstraction decouples the learning-and-solving framework from internal SCFT operations such as propagator solution, field iteration, and unit-cell optimization. The approach is therefore not limited to a particular SCFT implementation and can be applied to other thermodynamic models that provide the same input--output mapping.

\subsection{Active-Learning Algorithm}\label{sec:algorithm}

Building on the oracle abstraction, we construct a modular active-learning framework comprising four modules: the oracle, a surrogate learner, a phase-equilibrium solver, and an acquisition strategy. As illustrated in \fref{flow}, these modules execute an iterative learn--solve--query workflow to reduce the number of expensive thermodynamic evaluations.

\begin{figure}[H]
\centering
\includegraphics[width=1\linewidth,height=.54\textheight,keepaspectratio]{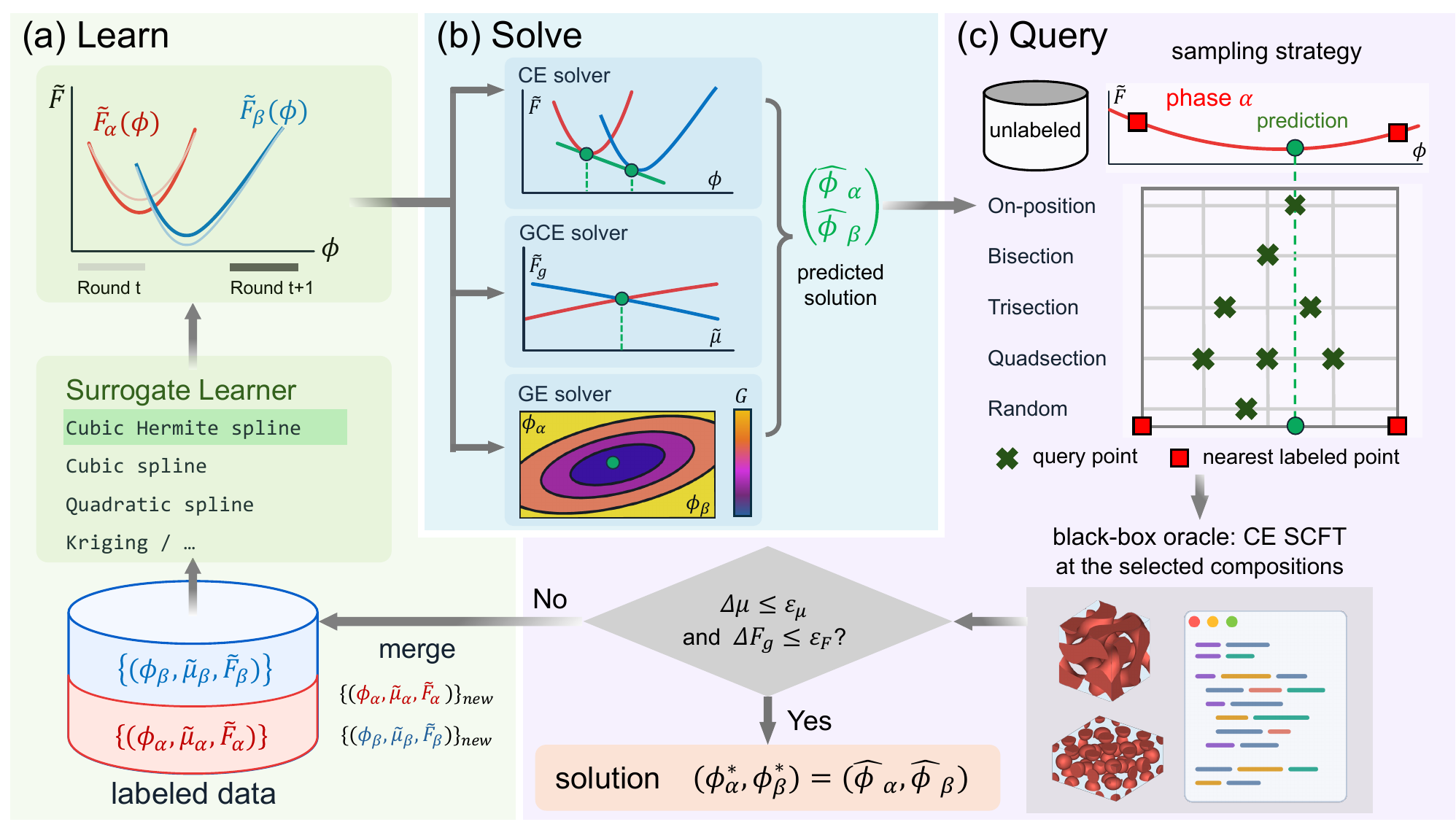}
\caption{Active-learning framework: (a) surrogate learning from accumulated CE labels; (b) coexistence prediction on the surrogate via the CE common tangent, GCE grand-potential intersection, or GE minimization; (c) acquisition and oracle query, with new labels merged until the predicted pair satisfies the coexistence criteria.}
\label{fig:flow}
\end{figure}

The process is initialized by evaluating the oracle at a small preselected set of discrete compositions for each candidate phase. Because the oracle returns phase-specific free energies and effective chemical potentials, the training labels are grouped by phase:
\begin{equation}
\mathcal D_p =\left\{ \left(\boldsymbol{\phi}^{p,i}, \widetilde F^{p,i}, {\boldsymbol{\widetilde\mu}}^{p,i}\right) \right\}_{i=1}^{N_p}
\label{eq:w12}
\end{equation}
where $p \in \{\alpha , \beta\}$ represents the candidate phase, and $N_p$ is the number of labels in phase $p$. The surrogate learner constructs continuous representations of the free energy and effective chemical potentials from these data. A solver then determines the predicted coexistence pair $\hat{\Phi} = (\hat{\boldsymbol \phi}_\alpha,\hat{\boldsymbol \phi}_\beta)$ on the surrogate. The predicted pair $\hat{\Phi}$ is reported as the equilibrium solution only when the SCFT labels at the current predicted compositions satisfy
\begin{equation}
\Delta\mu=\left\|\widetilde{\boldsymbol{\mu}}^{\alpha}-\widetilde{\boldsymbol{\mu}}^{\beta}\right\|_\infty\le\varepsilon_\mu, \qquad \Delta F_{g}=\left|\widetilde F_{g}^{\alpha}-\widetilde F_{g}^{\beta}\right|\le\varepsilon_F,
\label{eq:w13}
\end{equation}
where $\varepsilon_\mu$ and $\varepsilon_F$ are prescribed tolerances. Otherwise, an acquisition strategy selects new query compositions based on $\hat{\Phi}$ and the existing training set. The oracle evaluates these new points, and the resulting labels are merged into $\mathcal{D}_{p}$ for the next cycle of surrogate learning and solving.

\subsection{Surrogate Learners}\label{sec:learners}

The surrogate learner (\fref{flow}a) converts the discrete oracle labels into a continuous CE free-energy representation for each phase, so that the solver can evaluate $\widetilde F$ and $\widetilde{\boldsymbol{\mu}}$ at arbitrary compositions without additional oracle queries. Because each oracle label contains both a free-energy value and effective chemical potentials, both value-only and derivative-aware interpolation methods are included as candidate learners.

For binary systems ($n_c=2$), the candidate learners include linear interpolation, quadratic splines, cubic splines, and cubic Hermite splines (CHS)\cite{fritsch1980monotone}. CHS is included as the gradient-aware binary learner, which uses both the CE free energy and its gradient, i.e., the effective chemical potential, to construct the CE free-energy representation. For ternary systems ($n_c=3$), the free energy depends on two independent compositions. We investigate gradient-free bivariate interpolation methods, including linear, quadratic, cubic, Kriging, and inverse-distance-weighted interpolation, as well as gradient-utilizing methods including natural-neighbor interpolation and bivariate CHS\cite{feng2013piecewise}.

\subsection{Solvers}\label{sec:solvers}

Once the learner constructs a continuous CE free-energy representation, the GCE free energy follows from the Legendre transform of \sref{equilibrium}, and the GE free energy is obtained from the volume-fraction-weighted average of the two phases. This conversion allows the solver (\fref{flow}b) to use any of the three descriptions. Because the solver operates entirely on the surrogate, it determines the predicted coexistence pair $\hat{\Phi}$ without further oracle queries, and its cost is negligible compared with an SCFT evaluation.

Root-finding algorithms identify phase coexistence by solving the common-tangent equations in the CE description or the equality of GCE free energies. The CE common-tangent system is solved by trust-region iteration\cite{dennis1999trust,kelley2003solving}, while the GCE and GE problems use standard root-finding and optimization algorithms such as Brent's method\cite{brent1973algorithms} and BFGS\cite{fletcher2000practical,liu1989limited}, respectively. Alternative solvers\cite{alefeld1995algorithm,hestenes1952methods} are compared in the Supporting Information.

\subsection{Acquisition Strategies}\label{sec:acquisition}

When the predicted phase-coexistence pair does not satisfy the convergence criterion, an acquisition strategy selects new oracle-query points. Because the target is a thermodynamic solution rather than a globally uniform regression model, the acquisition rules are physics-guided and solution-driven. As shown in \fref{flow}c, we consider five strategies. On-position sampling is a greedy exploitation policy that directly queries the predicted coexistence coordinates and is applicable to mixtures with any number of components. For binary systems, interval-based policies place new points within the smallest known data interval containing the relevant predicted coordinate. Bisection sampling, trisection sampling, and quadsection sampling query one, two, or three evenly spaced points in this interval, respectively. Random sampling, as a naive baseline, selects one point uniformly at random from the same interval.

\section{Results and Discussion}\label{sec:results}

\subsection{Benchmarking of Active-Learning Components}\label{sec:components}

To identify an effective algorithm combination for the subsequent SCFT applications, we first benchmark the active-learning components using the numerical Flory--Huggins model as the oracle. Because the model provides an analytical free-energy expression, the compositions of the two coexisting phases can be obtained with high precision and serve as the reference for the benchmark cases. Here, we define the composition residual $\epsilon=\left\|\hat{\Phi}-\Phi_{\mathrm{ref}}\right\|_2$, where $\Phi_{\mathrm{ref}}$ is the reference solution, obtained with a trust-region method\cite{dennis1999trust} to an internal error tolerance of $10^{-15}$, and $\hat{\Phi}$ denotes the compositions predicted from the surrogate.

For the learner benchmark, we consider a binary A/B polymer blend with $N_A=0.5N$, $N_B=N$, and $\chi N=5.0$, where $N_A$ and $N_B$ are the polymerization degrees and $\chi$ is the Flory--Huggins interaction parameter. The acquisition strategy is fixed to on-position sampling, and the solver to trust-region root finding. \fref{selection}a shows the composition residual as a function of the cumulative number of additional oracle queries. The cubic spline approaches $10^{-5}$ after about 60 additional queries, whereas the quadratic spline remains near $10^{-3}$ over the same range. CHS reaches $10^{-10}$ with 8 additional queries, demonstrating that using both the free energy and its gradient (the effective chemical potential) is more efficient for learning the free-energy surface than using only the free energy to interpolate.

With CHS fixed, we then compare acquisition strategies for blends with $N_A=0.5N$ and $N_B=N$, varying $\chi N$ from 3.5 to 7.5 in increments of 0.5. For each $\chi N$ and each target residual, we record the number of queries required to reach that residual, and \fref{selection}b shows the average over the nine $\chi N$ values. On-position sampling requires fewer queries than bisection, trisection, quadsection, and random sampling at every tolerance, with averages of 8.4, 19.1, 24.9, 30.7, and 29.1 queries at $\epsilon=10^{-10}$, and this advantage grows with the target accuracy. Full-grid binary query-strategy benchmarks are provided in Section~S4 of the Supporting Information.

\begin{figure}[H]
\centering
\includegraphics[width=1\linewidth,height=.42\textheight,keepaspectratio]{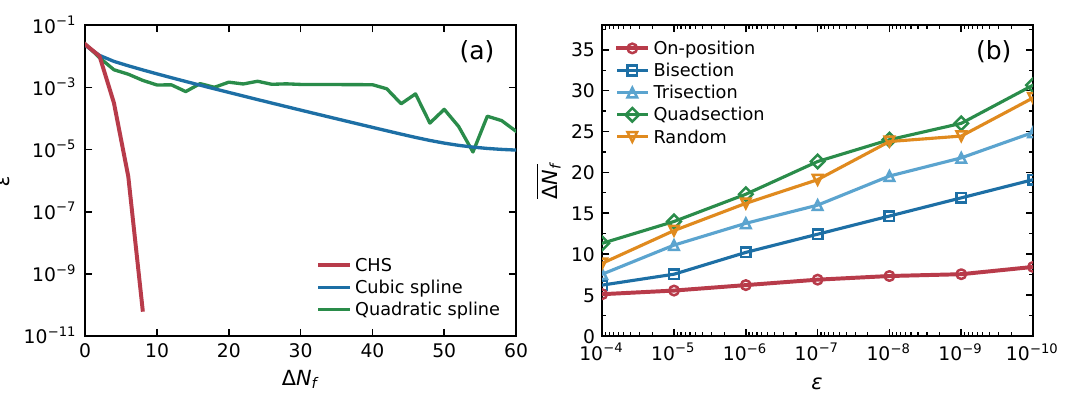}
\caption{Component benchmarks for the binary A/B blend. (a) Residual $\epsilon$ as a function of the number of oracle queries $\Delta N_f$ for cubic spline, quadratic spline, and CHS surrogate learners at $N_A=0.5N$, $N_B=N$, and $\chi N=5.0$. (b) Average number of oracle queries $\overline{\Delta N_f}$ required for different acquisition strategies to reach prescribed coexistence-coordinate residuals at $N_A=0.5N$ and $N_B=N$ with $\chi N$ from 3.5 to 7.5.}
\label{fig:selection}
\end{figure}

These benchmarks identify CHS combined with on-position sampling as the preferred active-learning algorithm. The same construction extends to ternary systems by replacing CHS with bivariate CHS, which uses the two independent composition variables and the corresponding gradient components. Benchmarks for ternary systems are provided in Section~S3 of the Supporting Information.

For a given surrogate, different solvers yield essentially the same predicted coexistence compositions at a cost negligible compared with that of an oracle evaluation, so the solver choice has little effect on active-learning performance, as detailed in Section~S5 of the Supporting Information. Based on these benchmarks, we adopt an optimized active-learning configuration for the subsequent ordered-phase SCFT calculations: CHS serves as the learner (bivariate CHS for ternary systems), trust-region root finding as the solver, and on-position sampling as the acquisition strategy.

\subsection{Ordered-Phase Coexistence in a Binary Blend}\label{sec:binary}

We now apply the active-learning configuration established in \sref{components} to SCFT calculations of ordered-phase coexistence in an $\mathrm{AB}_3/\mathrm{BA}_3$ blend in which both copolymers have $f_{\mathrm{A}}=0.25$ and $N_{\mathrm{AB}_3}=N_{\mathrm{BA}_3}=N$. The tolerances in the active-learning convergence criterion were $\varepsilon_\mu=10^{-4}$ and $\varepsilon_F=10^{-5}$. The detailed SCFT settings are provided in the Supporting Information. \fref{binary}a shows the computed two-phase coexistence regions among the sigma ($\sigma$), hexagonal (HEX), double-gyroid (GYR), and lamellar (LAM) phases in the $\phi_{\mathrm{BA}_3}$-$\chi N$ plane for $\chi N$ from 33.4 to 38. All three regions widen with increasing $\chi N$. The GYR-LAM region is the most sensitive: the width of its coexistence region increases from $5\times10^{-4}$ at $\chi N=33.4$ to $0.025$ at $\chi N=38$, whereas the $\sigma$-HEX and HEX-GYR widths increase from 0.036 to 0.042 and from 0.012 to 0.020, respectively. Narrow coexistence regions have also been noted as challenging in earlier GE-SCFT calculations\cite{mester2013numerical}. The present result illustrates the power of active learning in resolving closely spaced coexistence.

\begin{figure}[H]
\centering
\includegraphics[width=1\linewidth,height=.40\textheight,keepaspectratio]{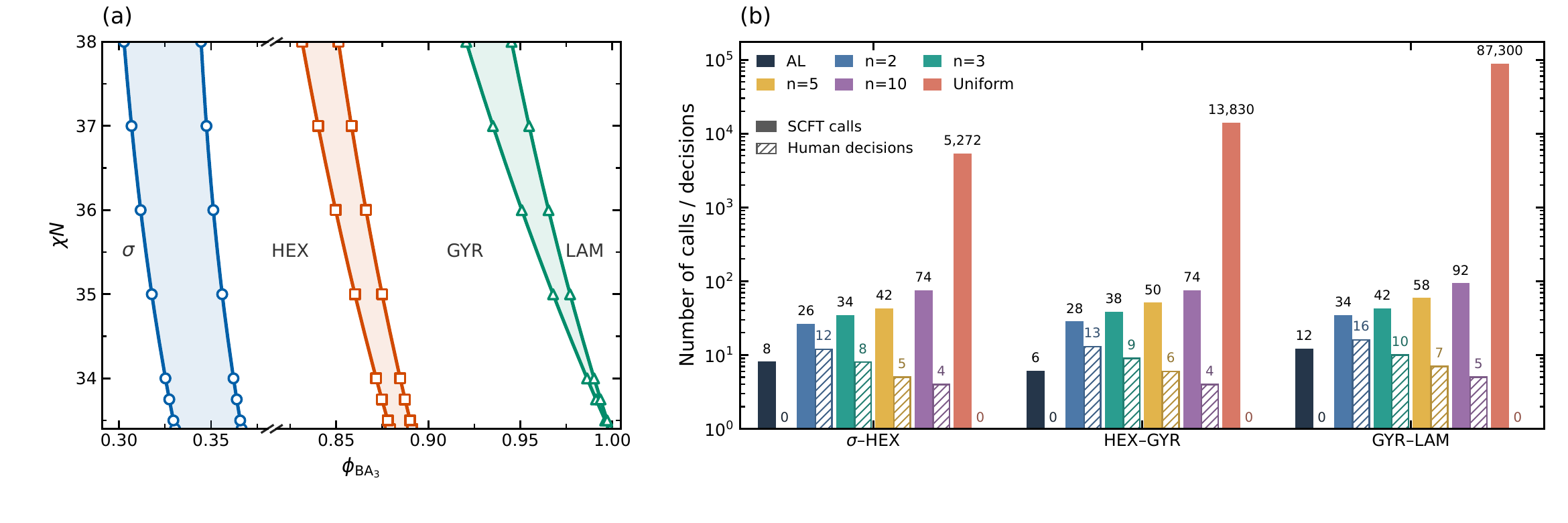}
\caption{(a) Coexistence compositions in the $\mathrm{AB}_3/\mathrm{BA}_3$ blend as a function of $\chi N$; (b) Comparison of SCFT calls and human decisions across active learning, CE-GCE-based n-section, and uniform dense division methods ($\chi N=38$).}
\label{fig:binary}
\end{figure}

To assess the efficiency of active learning, we compare it with conventional CE-GCE calculations based on two interval-refinement strategies: $n$-section refinement and uniform dense sampling of the $\mu$ interval. We also account for the human effort involved in the conventional CE-GCE workflow. In the manually operated $n$-section workflow\cite{magruder2022laves,case2023tuning,park2022alternating}, each refinement cycle requires reviewing the SCFT results, selecting the next chemical-potential interval, and preparing the next batch of calculations. We count each interval selection as one human decision. These manual steps require additional operation time, which could be comparable to the cost of a typical SCFT evaluation. The comparison uses the same chemical-potential precision, $\Delta\mu=10^{-4}$, and records both the number of additional SCFT calls and the number of human decisions required to select the next interval. For the CE-GCE calculations, the initial interval is the smallest interval between adjacent initial $\mu$ values at which the $F_g$ difference between the two phases changes sign. The subsequent new GCE SCFT calls are counted as the interval is refined.

\fref{binary}b and \fref{scan} quantify the comparison at $\chi N=38$. Active learning requires 8, 6, and 12 additional SCFT calls for $\sigma$-HEX, HEX-GYR, and GYR-LAM, respectively, excluding the six shared initial CE labels, and reaches $\Delta\mu=10^{-4}$ within these calls in all three cases. The $n$-section refinement with $n=2$--$10$ requires 26--92 calls, and uniform scanning (grey crosses in \fref{scan}) requires 5,272--87,300 calls. The corresponding savings are approximately 3--12 times relative to $n$-section and two to four orders of magnitude relative to uniform scanning. These CE-GCE costs are evaluated for the same initial $\widetilde{\mu}$ interval and target resolution. In conventional CE and GCE coexistence workflows, equilibrium points are typically located by uniform grid sampling in $\phi$ or $\widetilde{\mu}$, followed by interpolation and numerical solving\cite{magruder2022laves,case2023tuning,park2022alternating}. In practice, one can combine $n$-section refinement with uniform scanning, for example by narrowing the interval before scanning it uniformly. Even with such a combined strategy, however, the overall efficiency remains substantially inferior to that of active learning at the same target precision, as evident from the much steeper convergence slope of active learning relative to every $n$-section curve in \fref{scan}.

The comparison also differs in the degree of automation. Each $n$-section run requires 4--16 human decisions to select the next interval, whereas active learning requires none: the next query compositions are generated entirely by the acquisition strategy. Uniform scanning avoids human decisions, but only at the cost of thousands to tens of thousands of SCFT calls. Active learning therefore combines the low query count of interval refinement with a fully automated, algorithm-driven workflow, avoiding both the human interval selection of $n$-section and the excessive query count of uniform scanning.

\begin{figure}[H]
\centering
\includegraphics[width=1\linewidth,height=.36\textheight,keepaspectratio]{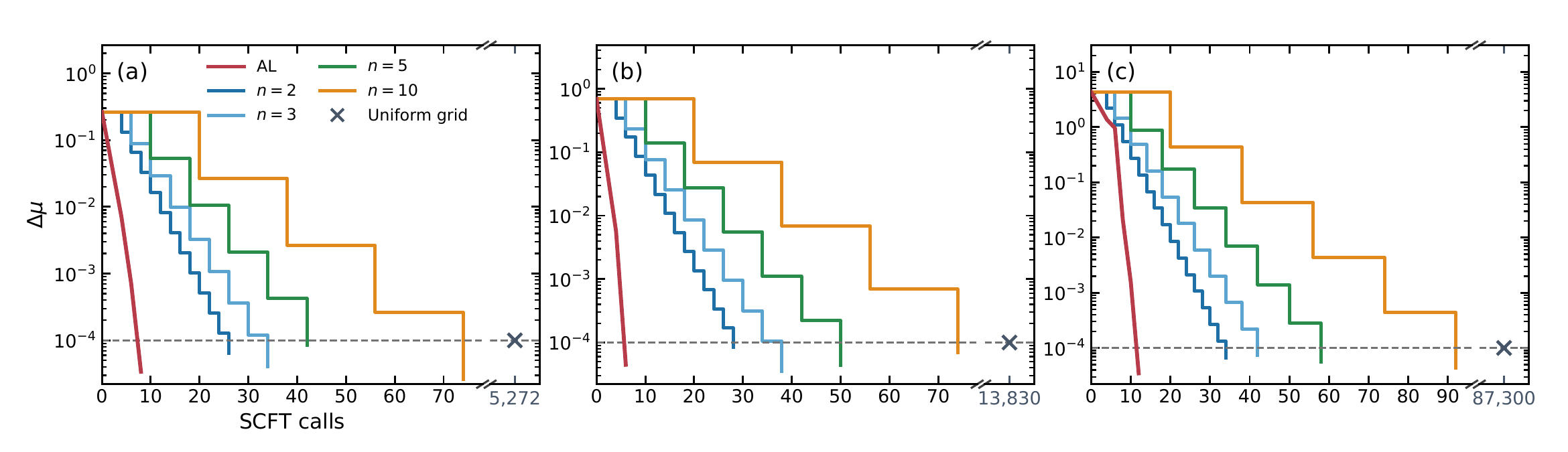}
\caption{Comparison of active learning (AL) with conventional CE-GCE refinement (n-section and uniform grid) at $\chi N=38$ for the (a) $\sigma$-HEX, (b) HEX-GYR, and (c) GYR-LAM coexistence pairs.}
\label{fig:scan}
\end{figure}

To analyze the mechanism behind the efficiency of active learning, we use the unified framework to present the GYR-LAM coexistence calculation at $\chi N=38$ in the CE, GCE, and GE descriptions. Starting from three labels per phase at $\phi=0.8$, 0.9, and 0.999, the algorithm rapidly localizes the predicted pair to a narrow region around the final coexistence compositions. As shown in the full-range views (\fref{representations}a,b), most of the composition and chemical-potential space remains sparsely sampled, whereas subsequent queries are highly concentrated near the true coexistence solution, avoiding unnecessary SCFT evaluations away from equilibrium. In the CE description (\fref{representations}c), the query points cluster around the common tangent of the two CE free-energy curves. In the GCE description (\fref{representations}d), the sampled labels concentrate near the intersection of the grand-potential curves, within a narrow range of $\widetilde{\mu}$. In the GE description (\fref{representations}e), the queries approach the minimum of the GE free-energy landscape plotted at a fixed reference composition $\phi_0=0.9334$ (round 2 is not shown because both predicted compositions lie above this plotting reference $\phi_0$). The subsequent learn--solve--query cycles with on-position sampling refine this estimate, and after six rounds the run reaches the target tolerances. It is worth noting that these 3 pictures are different representations of one learned CE free-energy surface, not independent calculations.

\begin{figure}[H]
\centering
\includegraphics[width=.96\linewidth,height=.55\textheight,keepaspectratio]{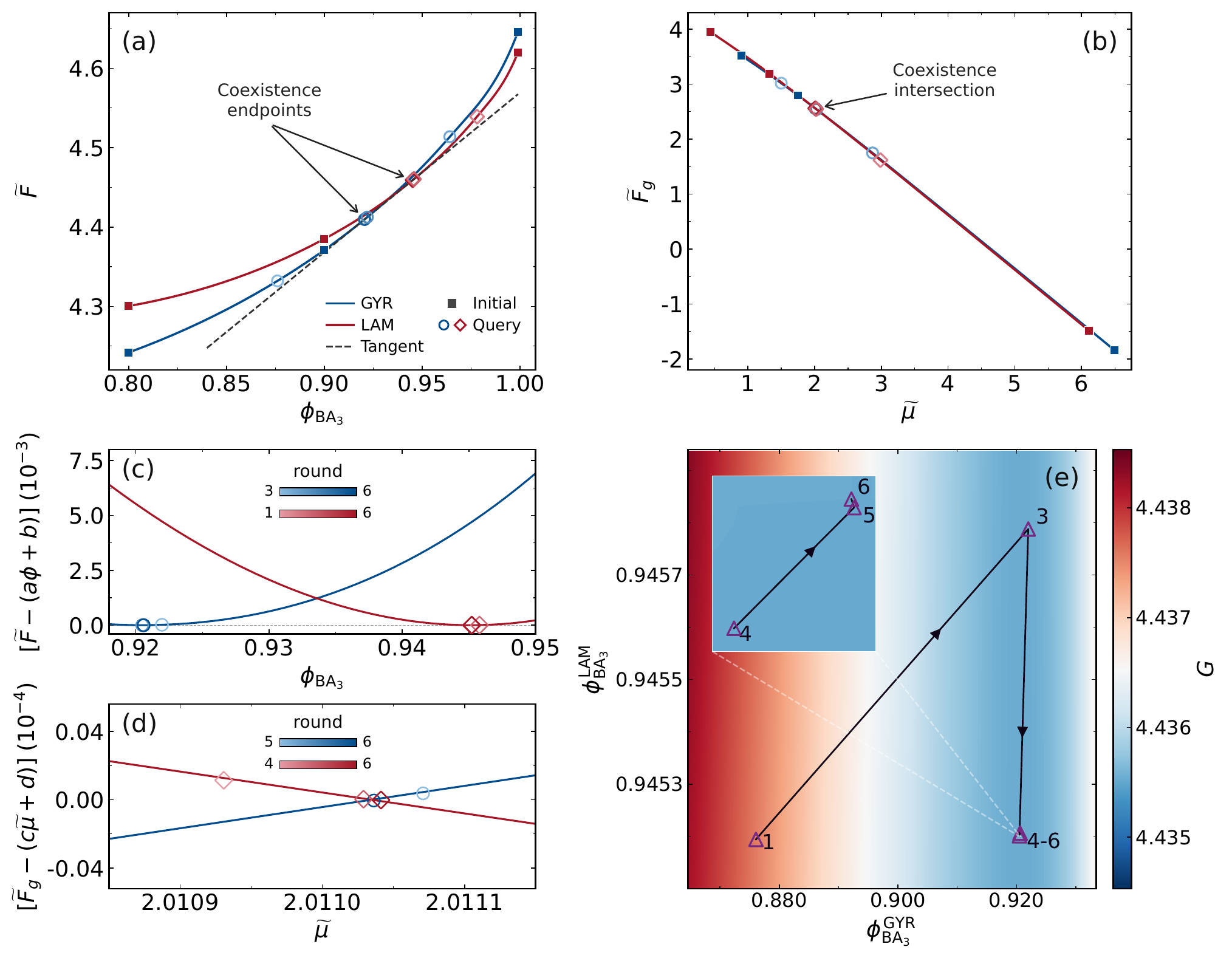}
\caption{Three representations of the GYR-LAM coexistence at $\chi N=38$ for a six-round active-learning run. (a) CE free-energy curves over the full sampled range with the common tangent, showing all initial labels and all six query rounds. (b) Corresponding GCE grand-potential curves and their coexistence intersection. (c, d) Magnified views of (a) and (b) near the coexistence region with a common linear trend subtracted from both phase curves for visualization. (e) GE energy landscape at a fixed reference composition with query sequence.}
\label{fig:representations}
\end{figure}

\subsection{Benchmarking with Other Advanced Coexistence Solvers}\label{sec:direct}

To further demonstrate the performance of the active learning algorithm, we next benchmark it against root-finding and optimization algorithms coupled directly to the SCFT oracle. Although it seems natural to adopt such standard algorithms to solve the phase coexistence by noticing the formulation we present in \sref{equilibrium}, they are rarely reported in the literature involving phase diagram construction. One exception is the work by Mester and coauthors\cite{mester2013numerical}. They applied a conjugate gradient algorithm to the optimization problem formulated in GE which directly calls the GE-SCFT oracle. For CE and GCE formulations, the standard algorithms are often operated on continuous curves interpolated from a fixed grid of SCFT evaluations like the uniform sampling detailed in \sref{binary}\cite{magruder2022laves,case2023tuning}. However, they are significantly different from the standard algorithms which we have implemented in this work to serve as baselines.

In particular, we implemented the trust-region Newton method to solve the CE common-tangent equations\cite{dennis1999trust,kelley2003solving}, Brent's method to locate the intersection of the GCE grand-potential curves\cite{brent1973algorithms}, and the BFGS method to minimize the GE free energy\cite{fletcher2000practical,liu1989limited}. These baselines together with our active learning algorithm used the same CE-SCFT oracle and thermodynamic convergence criteria, with six initial CE-SCFT evaluations shared across methods for each two-phase equilibrium. Newton and BFGS started at the coexistence compositions predicted by the first active-learning round. For Brent's method, the initial CE data were used to identify a chemical-potential interval across which the grand-potential difference between the two phases changes sign.

At $\chi N=38$, all four algorithms yielded nearly identical coexistence compositions (Table~S5). Although all three baselines substantially improved computational efficiency compared with the conventional CE--GCE workflow, active learning reduces the number of SCFT evaluations further to approximately half that of the best-performing baseline, as shown in \fref{solvers}. This is mainly because the baselines required additional SCFT evaluations at intermediate trial compositions. For example, the trust-region Newton algorithm evaluated nearby compositions to estimate the Jacobian by finite differences. Similarly, Brent's method often had to test several compositions for each phase to match a single trial chemical potential, while BFGS tested different step lengths during its line search. These extra trials led to more SCFT evaluations for all baselines than for our proposed active learning algorithm.

\begin{figure}[H]
\centering
\includegraphics[width=1\linewidth,height=.36\textheight,keepaspectratio]{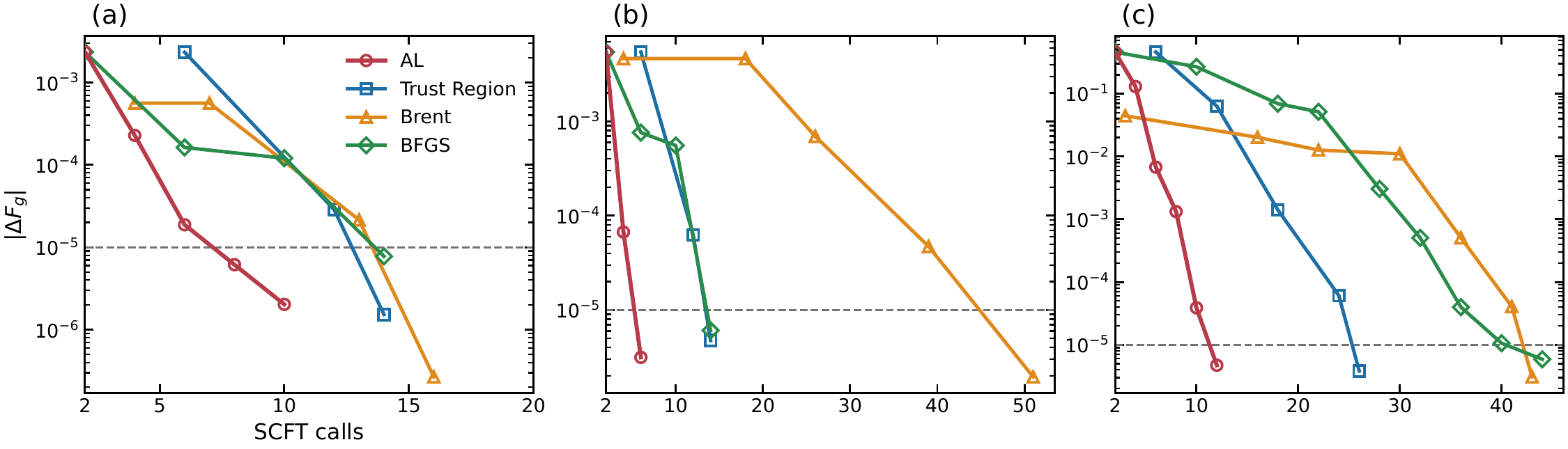}
\caption{Convergence of active learning and direct solvers at $\chi N=38$ for (a) $\sigma$-HEX, (b) HEX-GYR, and (c) GYR-LAM. The dashed line marks $|\Delta F_g|=10^{-5}$.}
\label{fig:solvers}
\end{figure}

\subsection{Application to Ternary Blend Phase Diagram}\label{sec:ternary}

We next apply the active-learning algorithm to SCFT calculations of phase coexistence involving ordered and disordered phases in a symmetric ternary A/B/AB blend at $\chi N=15$. The homopolymers have degrees of polymerization $N_{\mathrm{A}}=N_{\mathrm{B}}=0.2N$, and the symmetric diblock has $N_{\mathrm{AB}}=N$ and $f_{\mathrm{A}}=0.5$. The statistical segment lengths of A and B are equal. For this system, Yadav et al. used microphase boundaries to estimate the locations of the two-phase coexistence regions, rather than reporting these regions quantitatively\cite{yadav2019effects}. This is probably due to the fact that constructing precise two-phase coexistence regions for ternary systems with conventional CE-GCE methods presents substantial computational challenges: each tie line requires a separate two-phase SCFT calculation, and the cost accumulates as both coexistence boundaries are traced. In contrast, the active-learning method significantly reduces the SCFT evaluations required per coexistence calculation, as shown in \sref{binary}, making this repeated construction more tractable.

Using the active-learning algorithm to determine the coexisting compositions at each step, we trace each branch by varying one volume fraction. Data obtained during earlier tie-line calculations on the same branch are retained when updating the bivariate CHS surrogates to stabilize subsequent active-learning iterations. As presented in \fref{ternary}, we successfully resolve the LAM-HEX, LAM-DIS, HEX-DIS, HEX-FCC, and FCC-DIS two-phase coexistence regions, together with the central LAM-DIS-DIS, the LAM-HEX-DIS, and the HEX-FCC-DIS three-phase regions that connect the neighboring two-phase regions. Notably, Yadav et al. considered LAM, HEX, and BCC as ordered candidate phases and assigned the low-$\phi_{\mathrm{AB}}$ corners to BCC\cite{yadav2019effects}. When FCC is included, however, we found that FCC has a lower single-phase free energy than BCC over most of the region previously assigned to BCC, leaving only a narrow window where single-phase BCC is lower than both FCC and DIS. However, the lower convex hull\cite{wolff2011thermodynamic,mao2019phase} of the FCC and DIS free-energy surfaces lies below the BCC free-energy surface, eliminating this BCC window as well as metastable FCC-BCC and BCC-DIS coexistence, so direct FCC-DIS coexistence is the stable equilibrium in the corners and connects to the HEX-FCC-DIS three-phase region.

For three-phase coexistence, the active-learning algorithm predicts all three compositions simultaneously by enforcing equality of both effective chemical potentials and the grand potential, then evaluates these compositions through on-position sampling. For both two-phase and three-phase coexistence calculations, convergence requires the differences in grand potential and in each effective chemical potential between any two coexisting phases to fall below the prescribed branch-specific tolerances (Section~S9.1 of the Supporting Information). Because the competing free energies are closely spaced in the low-$\phi_{\mathrm{AB}}$ corners, tighter SCFT precision is required to suppress numerical noise along the FCC-DIS branch and at HEX-FCC-DIS, with $\varepsilon_F$ tightened to the $10^{-8}$ level and $\varepsilon_\mu$ to $10^{-6}$. The three-phase equilibrium formulation and the active-learning rounds for the ternary calculations are provided in Section~S9 of the Supporting Information.

\begin{figure}[H]
\centering
\includegraphics[width=.68\linewidth,height=.45\textheight,keepaspectratio]{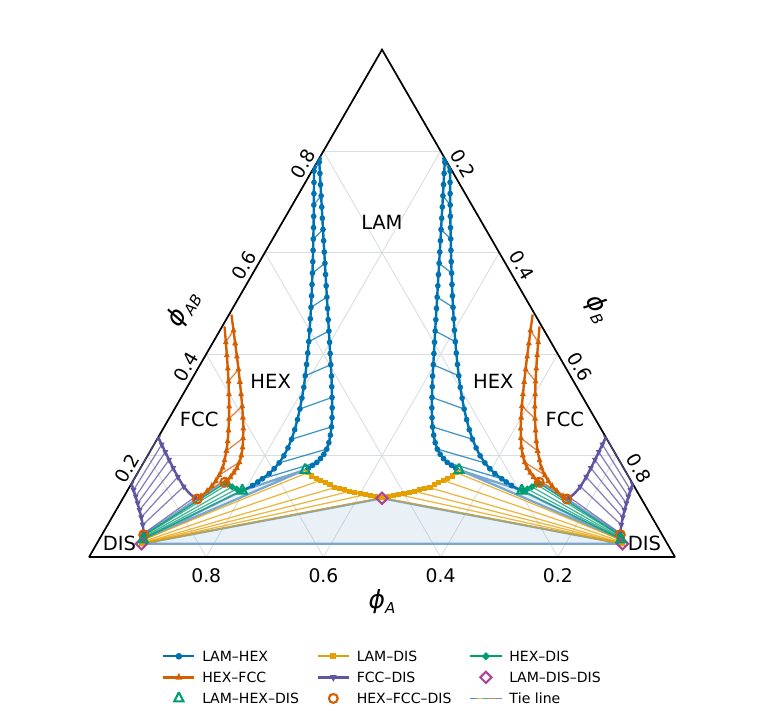}
\caption{Phase diagram of the symmetric A/B/AB blend at $\chi N=15$. Colored curves and symbols indicate two-phase boundaries, and thin lines represent tie lines. Shaded triangles denote three-phase regions, with open symbols marking their vertices.}
\label{fig:ternary}
\end{figure}

To assess the computational efficiency of active learning in ternary blends, we benchmarked it against the standard algorithms introduced in \sref{direct} for both two-phase and three-phase coexistence. All methods converged on the full set of 18 consecutive LAM--HEX tie lines, but the cumulative cost varied considerably (\fref{benchmark}a). Compared with all three standard algorithms, active learning reduced both the number of SCFT evaluations and the total number of internal field evaluations by more than one-third. This demonstrates that active learning retains a substantial efficiency advantage in this ternary blend.

For LAM--HEX--DIS coexistence, determining all three compositions simultaneously requires solving six coupled equations. We compared our active learning algorithm with trust-region Newton, the best-performing standard algorithm according to the two-phase benchmark. As shown in \fref{benchmark}b,c, the advantage of active learning was even more pronounced in this three-phase calculation. To meet the same chemical-potential and grand-potential tolerances, active learning required over 80\% fewer ordered-phase SCFT calls and internal field evaluations than either Newton implementation. Further benchmark details are provided in Section~S9.2 of the Supporting Information.

\begin{figure}[H]
\centering
\includegraphics[width=1\linewidth,height=.36\textheight,keepaspectratio]{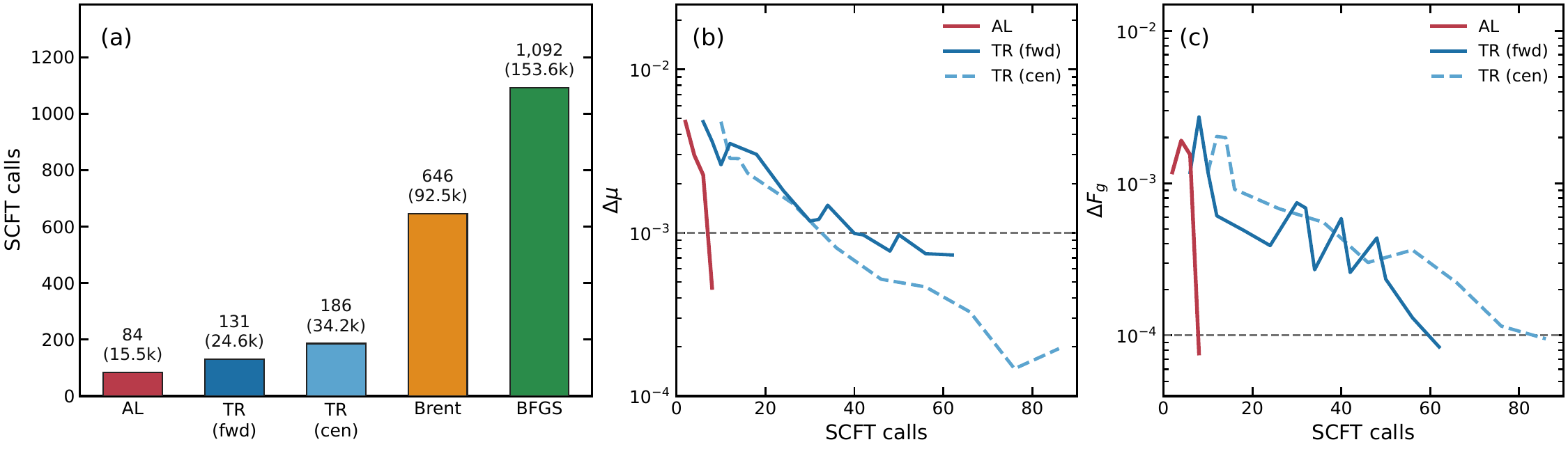}
\caption{Efficiency comparison of active learning and direct coexistence solvers for the symmetric A/B/AB blend at $\chi N=15$. (a) Cumulative ordered-phase SCFT calls and internal field evaluations across 18 consecutive LAM-HEX tie lines ($\phi_{\mathrm{B}}^{\mathrm{LAM}}=0.298$--$0.468$) for active learning (AL), forward-FD and central-FD trust-region Newton (TR), Brent root finding, and BFGS minimization. (b, c) Convergence of $\Delta\mu$ and $\Delta F_g$ for the LAM-HEX-DIS three-phase equilibrium. Dashed lines indicate the convergence criteria.}
\label{fig:benchmark}
\end{figure}

Overall, the advantages of active learning over the conventional CE-GCE workflow become even more pronounced in ternary polymer blends. Whereas the conventional CE-GCE workflow requires repeatedly scanning one chemical potential at fixed values of the other and manually identifying equilibrium intersections along each branch\cite{park2022alternating}, active learning automates both two-phase continuation and three-phase equilibrium within a unified CE-SCFT loop while reusing accumulated data across the two-dimensional surrogates. Consequently, the per-calculation reductions in both SCFT calls and human intervention compound across the entire phase diagram, making accurate multi-phase coexistence construction far more practical.

\section{Conclusion}\label{sec:conclusion}

In summary, we have developed a gradient-enhanced active-learning algorithm for efficient, automated phase-coexistence calculations in multi-component polymer systems. Our previously proposed unified CE framework enables coexistence calculations in CE, GCE, and GE representations using exclusively CE-SCFT evaluations. Combining gradient-informed surrogates with on-position sampling, the algorithm rapidly localizes coexistence compositions from sparse initial data and concentrates subsequent evaluations near them. This targeted sampling reduces unnecessary SCFT evaluations and removes human decision from the selection and refinement of search intervals.

Ordered-phase calculations for the binary $\mathrm{AB}_3/\mathrm{BA}_3$ blend quantify the advantage over the conventional CE-GCE workflow. At the same chemical-potential resolution, active learning reduces SCFT call counts by factors of approximately 3--12 relative to theoretical $n$-section requirements and by two to four orders of magnitude relative to uniform scanning. It achieves these savings through automated sampling, avoiding the repeated human inspection involved in manually refining the chemical-potential interval. Comparisons with other standard algorithms, such as trust-region Newton, Brent, and BFGS, further show that active learning requires approximately half the calls of the best-performing standard algorithm for each tested phase pair. The resulting binary phase diagram resolves coexistence regions over a range of $\chi N$, including closely spaced GYR-LAM endpoints.

In the ternary A/B/AB blend, the algorithm explicitly resolves coexistence curves previously represented schematically, together with adjoining three-phase equilibria. It also corrects the earlier phase assignment in the low-copolymer-fraction corners, replacing BCC with FCC and direct FCC-DIS coexistence. Comparisons with other advanced standard algorithms on both two-phase and three-phase equilibria further confirm substantial savings in SCFT calls and internal field evaluations. Because tracing ternary coexistence curves requires a sequence of coupled equilibrium calculations, reducing both SCFT evaluations and human intervention is particularly valuable for constructing these more demanding phase diagrams.

Our modular active learning framework could also be extended to locate spinodals and critical points by incorporating the corresponding stability and criticality criteria. For blends with more than three components, higher-dimensional surrogates such as Gaussian processes\cite{rasmussen2006gaussian,pradhan2018reconstructing} or radial basis functions could be employed. More broadly, this framework could extend efficient, automated phase coexistence calculations beyond SCFT to other thermodynamic models that provide both free energies and their composition derivatives.

\begin{suppinfo}
Bivariate cubic Hermite spline interpolation, benchmarks of the active-learning components, SCFT and solver settings, coexistence compositions, and computational costs for binary and ternary blends (PDF).
\end{suppinfo}

\section*{Data Availability}
\begingroup\raggedright
The numerical data and related scripts are available at \mbox{\url{https://github.com/PolyorderLab/GEAL-data}}. We used CubicHermiteSpline.jl (\mbox{\url{https://github.com/liuyxpp/CubicHermiteSpline.jl}}) for cubic Hermite spline interpolation and Polyorder.jl version 0.31.1 (\mbox{\url{https://www.yxliu.group/Polyorder.jl/dev/}}) for the SCFT calculations.\par
\endgroup

\begingroup\raggedright\interlinepenalty=10000
\providecommand{\latin}[1]{#1}
\makeatletter
\providecommand{\doi}
  {\begingroup\let\do\@makeother\dospecials
  \catcode`\{=1 \catcode`\}=2 \doi@aux}
\providecommand{\doi@aux}[1]{\endgroup\texttt{#1}}
\makeatother
\providecommand*\mcitethebibliography{\thebibliography}
\csname @ifundefined\endcsname{endmcitethebibliography}
  {\let\endmcitethebibliography\endthebibliography}{}

\endgroup
\end{document}